\documentclass[
    reprint,
    preprintnumbers,
    superscriptaddress,
    nofootinbib,
    amsmath,
    amssymb,
    aps
]{revtex4-2}

\usepackage{graphicx}
\usepackage{dcolumn}
\usepackage{bm}
\usepackage{multirow}
\usepackage[hidelinks]{hyperref}
\hypersetup{
  colorlinks=true,
  linkcolor=Black,
  urlcolor=Green,
  citecolor=Green,
}
\usepackage[dvipsnames]{xcolor}
\usepackage{supertabular}
\usepackage{float} 
\usepackage{adjustbox} 
\usepackage{comment}

\newcommand\tab[1][0.5cm]{\hspace*{#1}} 
\newcommand{\horiuchi}{\hyperlink{cite.Horiuchi_2021}{H21}} 
\newcommand{\kresse}{\hyperlink{cite.Kresse_2021}{K21}}
\newcommand{\ertl}{\hyperlink{cite.Ertl_2016}{E16}}

\begin{document}
\preprint{KEK-QUP-2026-0023, KEK-TH-2895}

\title{Interpreting the Diffuse Supernova Neutrino Background Signal: \\Flux and Spectral Hardness} 

\author{Andrew Caruso}
 \email{adcaruso@vt.edu}
\affiliation{Center for Neutrino Physics, Department of Physics, Virginia Tech, Blacksburg, VA 24061, USA}

\author{Shunsaku Horiuchi}
 \email{horiuchi@phys.sci.isct.ac.jp}
\affiliation{Department of Physics, Institute of Science Tokyo, 2-12-1 Ookayama, Meguro, Tokyo 152-8551, Japan}
\affiliation{Center for Neutrino Physics, Department of Physics, Virginia Tech, Blacksburg, VA 24061, USA}
\affiliation{Kavli Institute for the Physics and Mathematics of the Universe (WPI),
UTIAS, The University of Tokyo, Kashiwa, Chiba 277-8583, Japan}

\author{Tomoya Kinugawa}
 \email{kinugawa@shinshu-u.ac.jp}
\affiliation{Faculty of Engineering, Shinshu University, 4-17-1, Wakasato, Nagano-shi, Nagano, 380-8553, Japan}
\affiliation{Research Center for Advanced Air-mobility Systems, Shinshu University,  4-17-1, Wakasato, Nagano-shi, Nagano, 380-8553, Japan}
\affiliation{Research Center for the Early Universe (RESCEU), School of Science,  The University of Tokyo, Bunkyo, Tokyo 113-0033, Japan}

\author{Volodymyr Takhistov}
 \email{vtakhist@post.kek.jp}
\affiliation{International Center for Quantum-field Measurement Systems for Studies of the Universe and Particles (QUP),
High Energy Accelerator Research Organization (KEK), 1-1 Oho, Tsukuba, Ibaraki 305-0801, Japan}
\affiliation{Theory Center, Institute of Particle and Nuclear Studies (IPNS),
High Energy Accelerator Research Organization (KEK), 1-1 Oho, Tsukuba, Ibaraki 305-0801, Japan}
\affiliation{Graduate University for Advanced Studies (SOKENDAI), 1-1 Oho, Tsukuba, Ibaraki 305-0801, Japan}
\affiliation{Kavli Institute for the Physics and Mathematics of the Universe (WPI),
UTIAS, The University of Tokyo, Kashiwa, Chiba 277-8583, Japan}

\begin{abstract} 
The diffuse supernova neutrino background (DSNB) probes stellar core collapses across cosmic history. Motivated by the recent Super-Kamiokande (SK) DSNB indication, we investigate systematically how the DSNB input ingredients shape the DSNB. 
We explore 10,800 model combinations of binary stellar population synthesis, core-collapse outcome criteria, core-collapse neutrino modeling, and other inputs. Our fiducial electron
antineutrino DSNB flux of $3.8~\mathrm{cm^{-2}~s^{-1}}$ over $13.3-35$~MeV is in close proximity to the SK best-fit indication. 
When varying inputs individually around our fiducial model,
only a higher maximum proto-neutron star mass or a higher
core-collapse rate raises the flux above the $1\sigma$ interval of the SK indication. No input by itself lowers the flux below the $1\sigma$ interval of the SK indication. 
Keeping the core-collapse rate at its nominal value and varying all other inputs together, the highest flux model reaches some three times the SK best-fit indication. 
Future measurements of the DSNB flux and spectral hardness would help distinguish higher core-collapse rate normalizations from a larger high energy contribution from black hole forming collapses, opening a path toward DSNB astrophysics.
\end{abstract}

\maketitle

\section{\label{sec:intro}Introduction}

The collapse of a massive star's core produces an intense burst of
neutrinos that carries away $\sim 99\%$ of the released gravitational binding
energy
(see Ref.~\cite{janka_2012,raffelt_2025} for review).
The detection of  neutrinos from
SN~1987A~\cite{Kamiokande-II:1987idp,Bionta:1987qt,Alekseev:1988gp} 
together with its optical counterpart  constituted the first
multimessenger observation of a supernova and confirmed this basic theoretical picture, with an inferred total neutrino energy of a few
$\times10^{53}$~erg.
While the neutrino burst from an individual core-collapse provides
detailed insight into its dynamics, Galactic core-collapses are expected to occur only
a few times per century~\cite{Rozwadowska_2021}.

Complementary information on stellar populations across cosmic history
is encoded in the diffuse supernova neutrino background (DSNB) that constitutes a
persistent and nearly isotropic flux of neutrinos accumulated from all the past
core-collapses~\cite{Beacom_2010,ANDO_2023}.
The DSNB encompasses contributions from both successful
supernova explosions and collapses that result in black
hole (BH) formation without a luminous explosion.
Thus, it  offers a unique census of stellar core-collapse across the
Universe, with its intensity and spectral shape encoding the cosmic
core-collapse rate, the evolution of stellar progenitors and the
physics governing their collapse and neutrino emission.

After decades of experimental searches~\cite{Super-Kamiokande:2021jaq} the DSNB is
emerging as an observable signal. The Super-Kamiokande (SK) water Cherenkov detector, now loaded with
gadolinium to enhance neutron tagging of inverse beta decay
events~\cite{Beacom:2003nk,Super-Kamiokande:2021the}, reported the first
indication of the DSNB at $2.6\sigma$~\cite{Super-Kamiokande:2026sha} with
$\Phi_{\bar{\nu}_e}(E_\nu>13.3~\mathrm{MeV})
=3.6^{+1.6}_{-1.5}~\mathrm{cm}^{-2}~\mathrm{s}^{-1}$
for the spectral shape of Horiuchi et al.~\cite{Horiuchi_2009}.
Future observation prospects are further strengthened by JUNO~\cite{JUNO:2022lpc} and
~Hyper-Kamiokande~\cite{Hyper-Kamiokande:2018ofw}, with DUNE adding complementary sensitivity to
electron neutrinos~\cite{DUNE:2020ypp}.
These developments mark the transition from DSNB searches
toward measurements. Thus, the DSNB can be employed to investigate stellar
populations, core-collapse physics and neutrino processes across
cosmic history.  A key emerging question is what information about the
underlying astrophysics can be extracted from the measured
intensity and spectral shape of DSNB.

The DSNB spectrum depends not only on the cosmic core-collapse rate but
also on the properties and evolutionary histories of the progenitors,
the mechanisms governing their collapse  and the resulting neutrino
emission.
In particular, collapses that form BHs can contribute
appreciably to the DSNB at high energies
\cite{Lunardini_2009,Horiuchi_2017,Ekanger2024} as the proto-neutron
star accretes until it exceeds its maximum mass and this prolonged
accretion phase can produce more energetic neutrino emission than a typical
successful supernova explosion.
Since such failed explosions are faint or invisible
electromagnetically, the DSNB provides a  unique and complementary avenue for
investigating BH formation throughout the Universe.

Recently, studies have focused on another complexity that stems from the fact that the majority of massive stars interact with
a binary companion during their evolution
\cite{Sana_2012,Schneider_2024}.
Processes such as mass transfer, envelope stripping,
and stellar mergers can alter the internal structure
of progenitors, their subsequent collapse outcomes,
and their neutrino emission.
The implications of binary stellar evolution for the
DSNB were investigated extensively in Ref.~\cite{Horiuchi_2021},
while the impact of diverse core-collapse outcomes and
neutrino emission properties was studied 
in Ref.~\cite{Kresse_2021}.  
Recently, the analysis of Ref.~\cite{Lunardini_2026} incorporated
binary evolution together with models of black hole formation using
modern population synthesis and core-collapse simulations. 

In order to interpret DSNB observables, Ref.~\cite{lunardini_2026twoparameter} showed that the
observable DSNB spectrum above realistic detection thresholds is well
described by a normalization and a single spectral energy scale.
A central challenge in interpreting DSNB measurements is therefore to
establish how these  observable quantities depend on the underlying
astrophysics and especially in the presence of uncertainties
in stellar evolution, collapse outcomes  and neutrino emission.

In this work  we systematically investigate the DSNB across a broad
class of astrophysical models, with particular emphasis on the
information encoded in its normalization and spectral shape. We combine
stellar binary population synthesis with neutrino emission models from
neutron star (NS)  and BH forming core-collapses, employing a
two-parameter explodability criterion~\cite{Ertl_2016}, and calibrated on
one-dimensional core-collapse simulations~\cite{Kresse_2021}, to assign
collapse outcomes to evolved binary progenitors whose pre-collapse core
structure is not resolved. Our analysis encompasses over 10,000 model
combinations, spanning variations in stellar populations, binary
interactions, supernova explosion engines, the maximum NS baryonic mass
prior to BH formation, neutrino spectral properties, flavor conversion 
and the cosmic core-collapse rate.

Our systematic analysis differs from previous studies in three key respects. First, a calibrated 
simulation criterion allows BH formation to be treated
consistently for evolved binary progenitors. This contrasts with Ref.~\cite{Lunardini_2026} where the BH formation channel was fixed by parameters. Second, we consider joint variations of binary evolution,
collapse outcomes, neutrino emission, flavor conversion  and the
core-collapse rate within a single framework rather
than one at a time. Third, we connect the
observable normalization and spectral shape to the underlying
astrophysical ingredients and confront the results with the SK DSNB indication. Our study provides a detailed connection for interpreting future DSNB
measurements in terms of stellar evolution and BH formation, as a step
toward DSNB astrophysics.

The remainder of this paper is organized as follows.
In Sec.~\ref{sec:setup}, we describe the DSNB formalism,
stellar populations, and core-collapse models adopted
in our analysis.
In Sec.~\ref{sec:Methods}, we introduce our prescription
for determining collapse outcomes and associating
neutrino emission with stellar progenitors.
In Sec.~\ref{sec:Results}, we present our DSNB predictions,
investigate their dependence on astrophysical model
parameters and compare them with observations.
In Sec.~\ref{sec:Discussion}, we discuss the implications
for interpreting present and future DSNB measurements.
We conclude in Sec.~\ref{sec:Conclusion}.

\section{Astrophysical Framework}
\label{sec:setup}
\subsection{\label{subsec:DSNBFormalism}Diffuse Supernova Neutrino Background}

We calculate the differential DSNB flux following
the standard cosmological formulation~\cite{Beacom_2010,ANDO_2023} 
\begin{equation}
    \label{eqn:dsnbFlux}
    \frac{d\phi}{dE}
    = c\int_0^{z_{\max}}\frac{dz}{H(z)}R_{cc}(z)
    \left.\frac{dN_\nu}{dE'}\right|_{E'=(1+z)E},
\end{equation}
where $E$ is the neutrino energy observed at Earth,
$E'$ is the neutrino energy at source emission, $z$ is the redshift 
and $c$ is the speed of light.
The key components entering the DSNB prediction
are the cosmological expansion rate $H(z)$, the cosmic
core-collapse rate density $R_{cc}(z)$  and the
population-averaged, time-integrated neutrino emission
spectrum per core-collapse  $dN_\nu/dE'$.
We consider a spatially flat $\Lambda$CDM cosmology, for which
the Hubble expansion rate neglecting the radiation
contribution at the redshifts relevant to our analysis is $ 
    H(z)=H_0\sqrt{\Omega_m(1+z)^3+\Omega_\Lambda}$,  
where $H_0$ is the Hubble constant and $\Omega_m$ and
$\Omega_\Lambda$ are the present day matter and dark energy
density parameters, respectively. The values of said cosmological variables were taken from the Particle Data Group (PDG), Ref.~\cite{PDG_2026}. In our analysis we integrate the contributions from stellar core-collapses
up to redshift $z_{\max}=5$, as in Ref.~\cite{Kresse_2021} (hereafter \kresse{}).
Contributions from higher redshifts are strongly suppressed due to cosmological redshifting
in the $\sim 10-30$~MeV neutrino energy range relevant to typical experimental DSNB searches, as in SK.

The cosmic core-collapse rate density $R_{cc}(z)$  corresponding to the number of core-collapses per unit comoving
volume and unit cosmic time  includes both successful
supernova explosions and failed explosions.
Given the relatively short lifetimes of massive stars
compared to cosmological timescales  the core-collapse
rate can be related to the cosmic star formation rate
(SFR) density $\dot{\rho}_*(z)$ 
\begin{equation}
    \label{eqn:CCNSrate}
    R_{cc}(z)=\dot{\rho}_*(z)
    \frac{\int_{m_{1i}}^{m_f}
    \psi(M) dM}
    {\int_{m_{2i}}^{m_f}
    M\psi(M) dM},
\end{equation} 
where $\psi(M)$ denotes the stellar
initial mass function (IMF)  as a function of the
zero-age main-sequence (ZAMS) stellar mass $M$ of the progenitors.
The ratio of integrals in Eq.~\eqref{eqn:CCNSrate}
converts the total stellar mass formed into the number
of progenitors expected to undergo core-collapse. The IMF weighs each star by the probability for production depending on its mass $M$ \cite{Baldry_2003}.
Following \kresse{}  we adopt
$m_{1i}=8.7 M_\odot$ as the lower mass threshold for
core-collapse progenitors,  and $m_{2i}=0.1 M_\odot$
and $m_f=125 M_\odot$ as the lower and upper bounds
of the stellar mass distribution, respectively.
We employ the modified Salpeter A IMF of
Ref.~\cite{Baldry_2003} and the SFR parametrization
of Ref.~\cite{Yuksel_2008}, with the best fit parameters
inferred in Ref.~\cite{Mathews_2014}, consistent 
with analysis of \kresse{}.

 The cosmic core-collapse rate constitutes a significant
astrophysical uncertainty in DSNB predictions
(see, e.g., Ref.~\cite{Ekanger2024}).
Following the core-collapse rate estimates of \kresse{},
we adopt the present day rate density
\begin{equation}
    R_{cc}(0)=8.93^{+8.24}_{-3.01}\times10^{-5}
    ~\mathrm{Mpc}^{-3}~\mathrm{yr}^{-1},
\end{equation}
where the upper and lower uncertainties correspond to
the $1\sigma$ variations in the star formation history
considered in Ref.~\cite{Mathews_2014}. 
To incorporate the overall effects of the core-collapse rate
uncertainty we simply 
rescale the DSNB flux according to
\begin{equation}
    \label{eqn:CCNSeRescaling}
    \frac{d\phi}{dE}\longrightarrow
    \left(1\pm\frac{\sigma_\pm}{R_{cc}(0)}\right)
    \frac{d\phi}{dE},
\end{equation}
where $\sigma_+$ and $\sigma_-$ denote the positive
magnitudes of the upper and lower uncertainties on
the present day core-collapse rate, respectively,
and the corresponding sign is chosen in
Eq.~\eqref{eqn:CCNSeRescaling}.
We do not consider potential variations in the redshift dependence
of the cosmic star formation history.

The remaining component in Eq.~\eqref{eqn:dsnbFlux}
is the neutrino emission spectrum associated with
stellar core-collapse.
Following Ref.~\cite{Horiuchi_2021} (hereafter \horiuchi{})
and motivated by Ref.~\cite{Keil_2003}, we describe the
time-integrated neutrino number spectrum of an individual
core-collapse using a pinched quasi-thermal Fermi-Dirac distribution 
\begin{align} \label{eqn:nuSpec}
        \frac{dN_\nu}{dE}=&~ \frac{(1+\langle\alpha_\nu\rangle)^{1+\langle\alpha_\nu\rangle}}{\Gamma(1+\langle\alpha_\nu\rangle)}
        \left(\frac{E^{\langle\alpha_\nu\rangle}E^{tot}_\nu}{\langle E_\nu\rangle^{2+\langle\alpha_\nu\rangle}}\right)
        \\
        &\times\exp\left[{\frac{-(1+\langle\alpha_\nu\rangle)E}{\langle E_\nu\rangle}}\right]~, \notag 
\end{align}
where $\nu$ labels the neutrino or antineutrino species,
$\langle\alpha_\nu\rangle$ is the spectral
pinching parameter, $\langle E_\nu\rangle$ is the mean
neutrino energy, $E_\nu^{\rm tot}$ is the total energy
emitted in the corresponding neutrino species, and
$\Gamma$ denotes the gamma function.

The spectral parameters entering Eq.~\eqref{eqn:nuSpec}
depend on the progenitors, the collapse
dynamics  and whether the collapse results in NS or
BH formation.
Consequently, predicting the DSNB requires averaging
the individual emission spectra over the underlying
stellar population, accounting for the diversity of
progenitors and their collapse outcomes.
We focus on electron antineutrinos that
constitute the principal target of DSNB searches at
water Cherenkov and liquid scintillator detectors
through inverse beta decay 
$\bar{\nu}_e+p\rightarrow e^++n$.
Neutrino emission spectra of other flavors are also
included when accounting for flavor conversion, as
discussed in Sec.~\ref{sec:Methods}.

In the following sections, we introduce the stellar
population and core-collapse models adopted in our
analysis, including both isolated and binary stellar
evolution.
Since the population synthesis calculations do not
explicitly resolve the core-collapse dynamics and
resulting remnant formation, we establish a mapping
between the evolved stellar progenitors and neutrino
emission models calibrated on core-collapse simulations.
This procedure, described in Sec.~\ref{sec:Methods},
allows us to incorporate the contributions from both
NS-forming and BH-forming collapses into the DSNB prediction.

\subsection{Stellar Populations}\label{subsec:prog+engine}   

We consider ensembles of single star core-collapse progenitors. The first, which we call the isolated stellar model, consists of detailed stellar models evolved through core-collapse. The second, which we call the isolated population synthesis, originates from the same stellar sample as the binary population synthesis and evolves each star in isolation.

    \subsubsection{Isolated Stellar Model}
    \label{subsubsec:isolatedStellarModel}

Following \kresse{}  we consider the one-dimensional core-collapse simulations of 200 fully evolved single stars presented in Ref.~\cite{Sukhbold_2016}. We employ the respective one-dimensional core-collapse simulation data from the Garching group\footnote{\url{https://wwwmpa.mpa-garching.mpg.de/ccsnarchive/data/SEWBJ_2015/index.html}}. The grid combines the WH15 models of Woosley and Heger~\cite{Woosley_2015} at low masses, the SW14 models of Sukhbold and Woosley~\cite{Sukhbold_2014} at intermediate masses, and the WH07 models of Woosley and Heger~\cite{Woosley_2007} at high masses. Together they span ZAMS masses $M_{\rm ZAMS}$ from $9$ to $120M_\odot$. 

For a given explosion model  the collapse outcome depends non-trivially 
  on the initial stellar mass $M_{\rm ZAMS}$. 
Successful explosions and failed collapses resulting in BH formation alternate across
the mass range (see Fig.~1 of \kresse{}). It is thus challenging to infer the outcome
from $M_{\rm ZAMS}$ alone. We employ the full grid of simulated
progenitors to calibrate a criterion based on the pre-collapse core
structure that we subsequently apply to classify the progenitors in our
population synthesis as resulting in formation of a NS  or a BH (Sec.~\ref{sec:Methods}).
The same simulations provide the neutrino emission of each progenitor,
which underlies the spectra we assign to the classified populations.
The explosion models are described in section \ref{Explosion Mechanism}.
  
    \subsubsection{Isolated Population Synthesis}
    \label{subsubsec:IPS}

The progenitors of \kresse{} differ from those in the binary population
synthesis of \horiuchi{}. We therefore also consider an isolated population
synthesis taking the same initial population as the binary population
synthesis but evolved without binary
interactions (described below). For each progenitor both syntheses provide the supernova
type and the carbon-oxygen core mass $M_{\rm CO}$, from which we
estimate the core structure parameters $M_4$ and $\mu_4$
(discussed in Sec.~\ref{subsec:criterion}).

Unlike the \kresse{} models that are tracked through core-collapse to
the final remnant, the isolated population synthesis treats stellar evolution with
parameterized prescriptions and does not model core collapse. It
therefore does not determine whether a collapse results in a successful
explosion or BH formation. On the other hand, this ensemble provides far larger population
statistics containing 245,200 core-collapses from systems in which both components collapse and 171,002 from systems in which only one does, compared with the 200 progenitors of \kresse{}. Further
details are given in \horiuchi{}.

\subsection{Binary Population Synthesis}
\label{subsec:binarypop} 

Binary system evolution changes both the number of core-collapses and the
distribution of progenitor core masses. A binary merger can turn two potential
core-collapse events into one  or produce a collapsing star from two stars
that would individually remain below the collapse threshold. Mass
transfer and rotation after a merger also modify the carbon-oxygen
(CO) core masses of the stars that reach collapse. We consider both effects in our
 DSNB predictions.

We adopt the binary populations of \horiuchi{} and compare them with
the corresponding isolated population synthesis described above. We consider six binary models  described by combinations 
of the common envelope parameter  $\alpha_{\rm CE}\lambda\in \{0.1, 1\}$ with
three prescriptions for the effect of postmerger rotation on the CO
core mass (fiducial, extrapolated, and no rotation). Our reference
binary population model  employs $\alpha_{\rm CE}\lambda=1$ and the fiducial rotation
prescription. Tab.~\ref{tab:allCases} lists the model choices  and
App.~\ref{app:binary} provides the underlying prescriptions.

For each binary population synthesis  we include core-collapses from both merger
products and non-merging systems and account for the change in the
number of collapses relative to isolated evolution. The synthesis
provides the progenitor CO core masses and distinguishes hydrogen rich
(Type~II) from stripped-envelope (Type~Ibc) progenitors. To determine
their contributions to the DSNB we use the core-collapse calculations of
\kresse{} to assign NS or BH outcomes and
corresponding neutrino spectra, as described in
Sec.~\ref{sec:Methods}. This procedure connects the evolved binary progenitor
population to the integrated flux and the hardness
of the DSNB spectrum observables.    

\subsection{\label{Explosion Mechanism}Core-Collapse and Neutrino Emission Models}

We adopt the core-collapse outcomes and neutrino emission models from simulations of 
\kresse{}. Their single star sample combines three progenitor grids
(WH15, SW14, WH07) comprising 200 non-rotating, solar metallicity
stars with ZAMS masses of $9-120 M_\odot$.
We use the same progenitors for our isolated star population.
\kresse{} simulate core-collapse in spherical symmetry. Neutrino emission is modeled from the cooling inner core of the proto-NS
and employs an approximate treatment of neutrino transport in the surrounding
matter.

\begin{table*}[t]
    \centering
    \renewcommand{\arraystretch}{1.2}
    \begin{tabular}{ c|l|l }
    \hline  \hline
    Input Variable & Specifications & Reference \\
    \hline\hline
    Stellar Distribution
        & Single stars: Isolated Population Synthesis & \horiuchi{} \cite{Horiuchi_2021} \\ \cline{2-3}
        & Single stars: Isolated Stellar Model (WH07, WH15, SW14) & \kresse{} \cite{Kresse_2021} \\ \cline{2-3}
        & Binary stars: Binary Population Synthesis & \horiuchi{} \cite{Horiuchi_2021} \\
        & \tab Rotation models: Fiducial\textcolor{red}{$\star$}, Extrapolated, No Rotation & \\
        & \tab CE parameters: $\alpha_{\rm CE}\lambda = 0.1,\ 1.0$\textcolor{red}{$\star$} & \\
    \hline
    Central Engine Model
        & Calibrations: S19.8, N20, W18\textcolor{red}{$\star$}, W15, W20 & \kresse{} \cite{Kresse_2021} \\
    \hline
    BH/NS Distinguishability Criterion
        & 2-parameter criterion\textcolor{red}{$\star$}: $\mu_4=a(M_4\mu_4)+b$ & \ertl{} \cite{Ertl_2016} \\
        & 1-parameter criterion: $\mu_4 = c$ & \\
    \hline
    Max NS mass
        & Baryonic NS mass ($M_{NS,b}$) prior to BH formation: & \kresse{} \cite{Kresse_2021} \\
        & \tab (2.3, 2.7\textcolor{red}{$\star$}, 3.1, 3.5) $M_\odot$ & \\
    \hline
    Spectral Pinching Parameter
        & Neutron Star (NS)\textcolor{red}{$\star$}: $\alpha=3.5$ ($M_{NS,b}\leq1.6M_\odot$), & \kresse{} \cite{Kresse_2021} \\
        & \tab $\alpha=3.0$ ($M_{NS,b}>1.6M_\odot$) & \\
        & Black Hole (BH): $\alpha_{\rm BH}=$ 1, 1.5, 2.0\textcolor{red}{$\star$}, 2.5, 3.0 & \\
    \hline
    Flavor Conversions
        & without MSW effect & S05 \cite{Smirnov_2005} \\
        & with MSW effect, Inverted Hierarchy (IH) & \\
        & with MSW effect, Normal Hierarchy (NH) \textcolor{red}{$\star$}& \\
    \hline  \hline
    \end{tabular} 
    \caption{Summary of input variables considered, with corresponding specifications and references. The fiducial choices are denoted by red stars \textcolor{red}{$\star$}. Parameters $a$, $b$, and $c$ of the distinguishability criteria are adjusted for each set of variables to maximize the success fraction. $M_{NS,b}$ denotes the maximal baryonic NS mass prior to BH formation. The total number of combinations is 10,800; these do not exhaust all possibilities. All case combinations are then subject to the CCSN rate uncertainty via Eq.~(\ref{eqn:CCNSeRescaling}).
    }
    \label{tab:allCases}
\end{table*}

To account for uncertainty in the progenitor structure of SN~1987A 
\kresse{} use five central engine calibrations from
Ref.~\cite{Sukhbold_2016}. Each calibration uses a different
progenitor model (S19.8, N20, W18, W15, W20) to reproduce the
explosion energy, $^{56}$Ni yield  and basic neutrino emission
properties of SN~1987A. At the low mass end
around $9-12 M_\odot$ all five engines share a common calibration
set to the z9.6 progenitor, whose low explosion energy
 $\sim 10^{50} {\rm erg}$  and small $^{56}$Ni yield are consistent
with the Crab Supernova (SN 1054). For the single star population of \kresse{} 
the fraction of failed explosions  weighted by the initial mass
function is 17.9\%, 22.9\%, 26.9\%, 29.2\%  and 41.8\% for
S19.8, N20, W18, W15  and W20, respectively.

 Following \kresse{}  we distinguish successful and failed explosions. In a failed explosion, continued accretion
drives the proto-NS to collapse to a BH  
terminating the neutrino signal. We vary the limiting baryonic mass considering 
$M_{\rm NS,b}^{\rm lim} \in \{2.3, 2.7, 3.1, 3.5\} M_\odot$. 
Note that relating these to the maximum gravitational mass of a cold NS requires 
an equation of state and a model for the thermal state of the star.
For a given accretion history  a higher threshold
delays BH formation and prolongs neutrino emission. A BH can also
form through late fallback after a successful explosion. Such events
are rare in the single star parameter space. We include them with successful
explosions and neglect the additional neutrino emission from late
fallback, as in \kresse{}.

To construct the source spectra \kresse{} assume a
time independent pinching parameter $\alpha$ for the instantaneous
$\bar{\nu}_e$ emission. Comparison with detailed neutrino transport
simulations favors $\alpha=3.5$ for successful explosions with final
baryonic neutron-star masses $M_{\rm NS,b}\leq 1.6 M_\odot$ and
$\alpha=3.0$ for those with larger masses. The spectral shape is
less well constrained for failed explosions for which we consider
$\alpha_{\rm BH}\in \{1.0, 1.5, 2.0, 2.5, 3.0\}$.
These five choices  together with the five engines and four mass
thresholds  define 100 emission prescriptions for the combined
progenitor grid that we employ.

For the time integrated spectrum in Eq.~\eqref{eqn:nuSpec} we use
the effective flavor-dependent pinching parameter
$\langle\alpha_{\nu_i}\rangle$ obtained from the energy moments of
the integrated spectrum. Since the mean neutrino energy evolves
during emission the integrated spectrum is generally broader than
the instantaneous spectra even for constant $\alpha$. The tabulated
$\langle\alpha_{\bar{\nu}_e}\rangle$ therefore varies among progenitors
at fixed input $\alpha$. 

    \section{Connecting Stellar Evolution and Collapse}\label{sec:Methods}

In Tab.~\ref{tab:allCases} we summarize  the inputs to our DSNB calculations.
The specifications column gives the possibilities for each input 
and red stars mark the fiducial (reference) scenario. We consider as a model
a single combination of these possibilities and compute the DSNB flux
separately for each of the 10,800 combinations in the table.

The first consideration is the stellar population. We describe binary stars
using the binary population synthesis and single stars using either the 
isolated population synthesis or isolated stellar model. For the binary population synthesis  we further specify the
rotation model and the common envelope parameter. The collapse and
neutrino emission calculations for the isolated stellar models
introduce three further considerations of the central engine, the limiting
baryonic NS mass  and the spectral pinching parameter for failed
explosions. The remaining considerations concern the criterion for
distinguishing BH and NS formation 
and the treatment of neutrino flavor conversion as described below.

Population syntheses provide progenitor properties
but does not evolve until core collapse. However, the isolated stellar
model from one-dimensional simulations is evolved through collapse and provide a remnant BH or NS classification and
neutrino emission for each progenitor. For each central engine, we
use the simulated outcomes across all three isolated star progenitor
grids to derive a criterion for BH or NS formation. We first describe
how we derive this criterion and apply it to the progenitors in a
chosen population synthesis calculation. We then describe how we use
the resulting classification and the neutrino emission models to
compute the population-averaged neutrino spectrum that enters the
DSNB flux.

\subsection{Distinguishing Black Holes and Neutron Stars}
\label{subsec:criterion} 

Our population synthesis calculations for single and binary stars do not
track core-collapse through compact remnant BH and NS formation. Thus, to assign a
neutrino spectrum to each progenitor  we calibrate the two-parameter
criterion of Ertl et al.~\cite{Ertl_2016} (hereafter \ertl{}) against
the simulated collapse outcomes of the isolated star models in \kresse{}.
We consider the BH
class to comprise failed explosions in which continued accretion leads to
BH formation. On the other hand NS class comprises successful explosions  including
those in which fallback later produces a BH.

    \begin{figure}[t]
    \centering
    \includegraphics[width=1.0\linewidth]{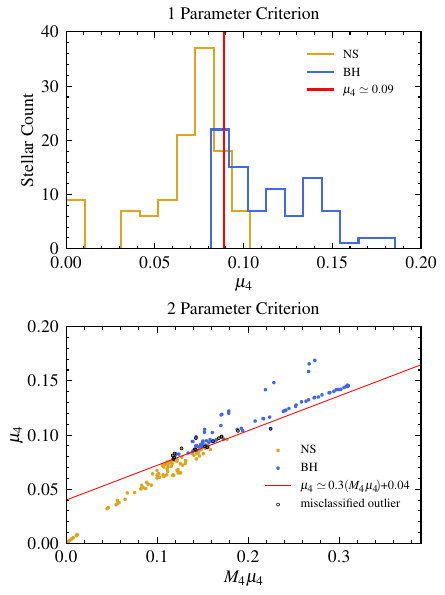}
    \caption{One-parameter and two-parameter criteria for classifying NS and BH core-collapse
outcomes in the isolated star models for the fiducial W18 engine and
maximum baryonic NS mass of $2.7 M_\odot$. Colors indicate the
simulated outcome considering our DSNB convention, with dark yellow for the NS
class and blue for the BH class. In the top panel  the red line marks
the one-parameter threshold $\mu_4\simeq0.09$, which correctly classifies $\sim88\%$ of the
models. In the bottom panel  the red line marks the fitted two-parameter boundary
$\mu_4\simeq0.3(M_4\mu_4)+0.04$, which correctly classifies $\sim92\%$ of the models.
Black circles mark misclassified outlier models with BH class progenitors on or
below the fitted line and NS class progenitors above it.}
    \label{fig:criteria}
\end{figure}

The criterion employs quantities from the stellar profile just before 
collapse. We consider $r_4$ to be the radius at which the entropy per baryon reaches
$4k_{\rm B}$  and  $m(r)$ to be the mass enclosed within radius $r$.
The enclosed mass at $r_4$ in solar units is
\begin{equation}
    M_4 = \frac{m(r_4)}{M_\odot}.
    \label{eqn:M4}
\end{equation}
To quantify how rapidly the enclosed mass increases with radius
just outside this shell we  consider
\begin{equation}
    \mu_4 =
    \left.
    \frac{d(m/M_\odot)}{d\bigl(r/(1000 {\rm km})\bigr)}
    \right|_{r_4}.
    \label{eqn:mu4}
\end{equation}
Following \ertl{} we evaluate this gradient as the average over the
$0.3 M_\odot$ immediately outside $r_4$. In their exploding models  shock revival
typically began around the time this shell reached the stalled shock.
At that stage  $M_4$ traces the proto-NS mass and $\mu_4$ traces the
mass accretion rate. Accretion has two competing effects. Infalling
matter exerts ram pressure on the shock  while accretion onto the
proto-NS powers neutrino emission that can help revive the shock.
The product $M_4\mu_4$ traces this accretion-powered neutrino luminosity.

Following \ertl{} we perform a linear fit $y(x)=ax+b$ in the
plane $(x,y)=(M_4\mu_4,\mu_4)$. We assign progenitors above the line
to the BH class and those on or below it to the NS class. For each
central engine  we consider $a$ and $b$ to maximize the fraction of
isolated star models whose assigned class agrees with the simulated
outcome. For comparison we also fit a one-parameter threshold $c$ by the
same procedure, assigning progenitors with $\mu_4>c$ to the BH class.

Of the criteria we tested the two-parameter criterion gives the highest
fraction of correctly classified models  and we adopt it as our fiducial
approach. We find that for the fiducial W18 scenario the fitted boundary 
$\mu_4(x)\simeq0.3(M_4\mu_4)+0.04$ reproduces $\sim 92\%$ of the simulated outcomes,
compared with $\sim 88\%$ for the one-parameter threshold $\mu_4\simeq0.09$, as depicted on
Fig.~\ref{fig:criteria}. Our fit is close to the W18 boundary obtained
by \ertl{} from a larger progenitor sample. Using additional stellar structure
information  Maltsev et al.~\cite{Maltsev_2025} obtained more than
$99\%$ agreement with their semi-analytic collapse model.  However, our criterion is calibrated on the same simulations that
provide the neutrino spectra for each class  and thus the remnant outcomes and
emission are assigned consistently.

We apply the calibrated criterion to both single and binary population syntheses,
estimating $M_4$ and $\mu_4$ from the progenitor CO core properties
as described below. Applying it to stars that have undergone binary
interaction assumes that the relation between core structure and
collapse outcome found for single stars is also similar for these
progenitors. When computing the DSNB directly from the isolated star
models of \kresse{}  we use their simulated outcomes.

\subsection{Neutrino Emission from Single and Binary Progenitors}\label{subsec:DSNBcomputation}

For each model in Tab.~\ref{tab:allCases} we calculate the
time-integrated neutrino number spectrum per core collapse. The
isolated star simulations of \kresse{} provide both the collapse
outcomes and the neutrino emission. We use these spectra directly
for the isolated stellar model and assign them to progenitors in
the single  and binary star population syntheses as described below.

\subsubsection{From Progenitor Properties to Neutrino Spectra}

    \label{subsubsec:CritAcquire}

For each central engine considered we match the isolated progenitor models
to their collapse simulations by ZAMS mass
$M_{\rm ZAMS}$. Each matched model then contains information on pre-supernova core
structure, a simulated collapse outcome  and a neutrino spectrum
for each flavor. To average over this parameter grid we weight each model
by the expected number of progenitors in the initial mass interval
it represents. 

We employ the modified Salpeter~A
initial mass function (IMF) $\psi(M)$~\cite{Baldry_2003}.
Thus, we take
\begin{equation}
    \left\langle \frac{dN_\nu}{dE'} \right\rangle
    = \sum_i w_i \frac{dN_{\nu,i}}{dE'},
\end{equation}
where
\begin{equation}
    w_i =
    \frac{\int_{\Delta M_i}\psi(M)dM}
         {\int_{m_{1i}}^{m_f}\psi(M)dM}
\end{equation}
and $i$ labels the isolated star progenitor models for the chosen
central engine. Each model has ZAMS mass $M_i$ and represents a mass
bin $\Delta M_i$. Its weight $w_i$ is the fraction of core-collapse
progenitors in that bin under the adopted IMF.
Here $E'$ is the emitted neutrino energy, and the denominator covers
the core-collapse progenitor range  from $m_{1i}=8.7 M_\odot$ to
$m_f=125 M_\odot$. The interval
$\Delta M_i$ extends to the midpoints between neighboring grid
masses.
For the fiducial W18 model  the unweighted grid contains $\sim 57\%$ NS
and $\sim 43\%$ BH outcomes. On the other hand, with IMF weighting one obtains $\sim 73\%$ NS and $\sim 27\%$ BH,
consistent with Tab.~1 of \kresse{}.

For the population syntheses  we first estimate $M_4$ and $\mu_4$
for each progenitor. Our calculations provide the CO core
mass $M_{\rm CO}$, but do not resolve the pre-supernova core structure
or track the central carbon mass fraction at carbon ignition 
$X_{\rm C}$. Therefore, we estimate $X_{\rm C}$ separately for
hydrogen-rich and envelope-stripped progenitors that we associate
with Types~II and~Ibc, respectively. Defining $x=M_{\rm CO}/M_\odot$ 
we adopt
\begin{align}
    X_{{\rm C},{\rm II}}(x) ={}&
    0.0589224 + 0.105554x - 0.0354793x^2 \nonumber\\
    &+ 0.00431175x^3 - 0.0001816x^4
    + \frac{0.138949}{x},
    \label{eq:xc_typeII}\\
    X_{{\rm C},{\rm Ibc}}(x) ={}&
    0.0532423 + 0.109951x - 0.0236057x^2 \nonumber\\
    &+ 0.00191634x^3 - 5.46031\times10^{-5}x^4 \nonumber \\
    & + \frac{0.171758}{x}.
    \label{eq:xc_typeIbc}
\end{align}
We use these fits to construct separate tables of $M_4$ and $\mu_4$
for the two progenitor types from the KEPLER CO-core models of
Patton and Sukhbold~\cite{PattonSukhbold2020}. At each grid mass
$x\in \{2.5,2.6,\ldots,10.0\}$  we select the tabulated  
  carbon
    mass fraction $X_{\rm C}$ nearest to the value given by the
    corresponding fitting function and extract the associated
 $M_4$ and $\mu_4$.

We then apply the criterion of Sec.~\ref{subsec:criterion} to assign
each population synthesis progenitor to the NS or BH class. Within
that class we select the nearest isolated star model in
$(M_4,\mu_4)$ for the considered engine. From this model we adopt the
total emitted energy $E_\nu^{\rm tot}$, mean energy
$\langle E_\nu\rangle$ and pinching parameter $\alpha_\nu$ for
each of $\nu_e$, $\bar\nu_e$  and $\nu_x$ contribution. Here $\nu_x$ denotes
the spectrum of one species taken to be the same
for $\nu_\mu$, $\bar\nu_\mu$, $\nu_\tau$ and $\bar\nu_\tau$.
We construct each progenitor's spectrum before averaging over
the population.

Some synthesis progenitors lie outside the range of considered core structures
covered by the isolated star models. Assigning them all to the nearest
models at the edge of the grid would result in those models having an artificial
concentration of sources. Therefore, we exclude these progenitors from
the spectral average and re-normalize the weights of the retained
population. The excluded fraction quantified relative to the original
synthesis population is $\sim 6.8\%$ for the fiducial binary model and
$\sim 28.8\%$ for the maximum flux binary model. The predominant majority of progenitors
in these cases are classified as forming BHs, so their treatment affects
the relative NS and BH contributions. 

The population syntheses already sample the IMF. We average the assigned
spectra with their population weights and retain the relative abundances
of the NS and BH classes. For the binary calculations  we also account
for the change in the number of core collapses produced by a given
initial stellar population. As in \horiuchi{}  we employ the factor
$f_b$ indicating the ratio of the number of core collapses with binary evolution
to the number obtained when the same initial population evolves in
isolation. This factor accounts for the change
in the collapse rate, while the population average gives the neutrino
yield per collapse.

    \subsubsection{Neutrino Flavor Conversion} \label{subsubsec:flavorConversions}

Flavor conversions can play a prominent role and complicate  supernovae physics. To account for this, we consider a simplified approach following \horiuchi{} and \kresse{}, by including only the Mikheyev-Smirnov-Wolfenstein (MSW) effect or adiabatic neutrino evolution in matter during the supernova \cite{Chakraborty_2011,Lunardini_2012}.  Furthermore, the neutrino flux will depend on the choice of neutrino mass hierarchy, whereby conventionally $\Delta m_{\text{solar}}^2=\Delta m_{21}^2=m_2^2-m_1^2>0$, such that there are two possibilities:
    normal hierarchy NH ($m_1<m_2<m_3$) and inverted hierarchy IH ($m_3<m_1<m_2$).

Denoting
the population averaged source spectra by $F_\nu^0(E')$, we write
\begin{equation}
    F_{\bar\nu_e}(E')
    = \bar p~F^0_{\bar\nu_e}(E')
    + (1-\bar p)~F^0_{\bar\nu_x}(E'),
\end{equation}
where 
\begin{equation}
    \bar p =
    \begin{cases}
        1,                  & \text{no conversion},\\
        \cos^2\theta_{12},  & \text{MSW, NH},\\
        0,                  & \text{MSW, IH} 
    \end{cases}
\end{equation}
specifies considered scenarios \cite{Smirnov_2005} (S05).
Here $F^0_{\bar\nu_x}=F^0_{\nu_x}$ is the spectrum per  
species. The MSW expressions neglect terms of order
$\sin^2\theta_{13}$ in the survival probabilities. We take
$\theta_{12}$ from Ref.~\cite{PDG_2026} and omit collective flavor
conversion in this calculation. Finally, we insert
$F_{\bar\nu_e}(E')$ into Eq.~\ref{eqn:dsnbFlux} with
$E'=(1+z)E$ to obtain the DSNB flux for each model in
Tab.~\ref{tab:allCases}.

    \section{\label{sec:Results}DSNB Flux and Spectrum}

\begin{figure}[t]
    \centering
    \includegraphics[width=1.0\linewidth]{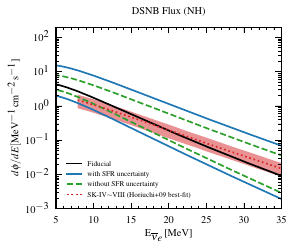}
    \caption{DSNB $\bar\nu_e$ flux for normal mass ordering and the
two-parameter collapse criterion. The black line shows the fiducial
model. Dashed green (solid blue) lines provide a range of all model combinations we consider
without (with) the core-collapse rate uncertainty. The red dotted curve
and band show the 6~MeV  temperature model template of Horiuchi et al.~\cite{Horiuchi_2009}
at the SK best fit normalization and its $\pm1\sigma$ range for the
SK-IV-VIII data  (5003 days)~\cite{Super-Kamiokande:2026sha}. SK fits the
normalization of this fixed template.}
    \label{fig:DSNBindication}
\end{figure}

\subsection{Predicted Flux and Observational Indication}
\label{subsec:dsnb_sk}

We depict our DSNB flux predictions in Fig.~\ref{fig:DSNBindication}. For the fiducial binary population we adopt the fiducial rotation prescription and common envelope parameter $\alpha_{\rm CE}\lambda=1$. We adopt the W18 engine  $M_{\rm NS,b}^{\rm lim}=2.7~M_\odot$, BH spectral pinching $\alpha_{\rm BH}=2$, the two-parameter collapse criterion and MSW conversion with normal mass ordering (NH), as shown in Tab.~\ref{tab:allCases}. Unless otherwise specified, $\Phi$ denotes the integrated $\bar\nu_e$ flux over $13.3-35$~MeV. For the fiducial and highest flux models  extrapolating the fitted spectra of Eq.~\eqref{eq:dsnb_tail_fit}  above 35~MeV gives a percent-level contribution to the flux above 13.3~MeV.

SK reports a $2.6\sigma$ indication of the $\bar\nu_e$ DSNB. Considering the 6~MeV emission model of Horiuchi et al.~\cite{Horiuchi_2009} as the signal template SK finds a flux of $3.6^{+1.6}_{-1.5} \mathrm{cm^{-2} s^{-1}}$ above 13.3~MeV \cite{Super-Kamiokande:2026sha}. This is shown by the red dotted and band in Fig.~\ref{fig:DSNBindication}. Our fiducial prediction (black solid) is $\Phi=3.78 ~\mathrm{cm^{-2}~s^{-1}}$ over $13.3-35$~MeV, which is consistent with the SK indication within errors\footnote{As can be seen from Fig.~\ref{fig:DSNBindication}, our fiducial model has a slightly lower temperature compared to the signal template adopted by SK, but spectral differences remain a target for the future (Sec.~\ref{sec:Discussion}).}. 

\begin{figure}[t]
    \centering
    \includegraphics[width=1.0\linewidth]{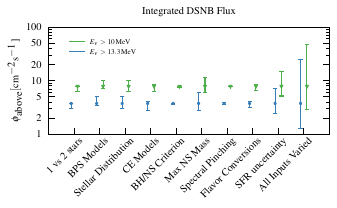}
    \caption{Integrated $\bar\nu_e$ DSNB flux in $10-35$~MeV (green triangles) and $13.3-35$~MeV (blue circles) energy ranges. The respective fiducial fluxes are 7.84 and $3.78~\mathrm{cm^{-2}~s^{-1}}$, respectively. Each vertical bar spans the model extrema obtained by varying the indicated input quantity about the fiducial model. The rightmost entry varies all inputs simultaneously. CE models here denote the central engine calibrations in Tab.~\ref{tab:allCases}.} 
    \label{fig:intDSNBflux}
\end{figure}

In Fig.~\ref{fig:intDSNBflux} we show the effect of varying each input quantity with respect to the fiducial model for two energy intervals. The fiducial flux is $7.84~\mathrm{cm^{-2}~s^{-1}}$ in $10-35$~MeV and $3.78~\mathrm{cm^{-2}~s^{-1}}$ in $13.3-35$~MeV. Table~\ref{tab:dsnbinputranges} gives the extrema for both intervals together with the parameters of the spectral fit discussed below. The final entry in the figure varies all inputs together. 

When varying inputs individually, only a higher limiting proto-NS mass (up to $\sim 6.14~\mathrm{cm^{-2}~s^{-1}}$) or a higher core-collapse rate (up to $\sim 7.26~\mathrm{cm^{-2}~s^{-1}}$) raises $\Phi$ above the upper end of the $1\sigma$ interval of the SK indication. No input by itself lowers the flux below the $1 \sigma$ interval of the SK indication. The core-collapse rate alone yields a model flux range $\Phi=2.50-7.26~\mathrm{cm^{-2}~s^{-1}}$ for the fiducial input setup. For a comparison of rates inferred from star formation measurements with direct core-collapse rate measurements, see, e.g., Ref.~\cite{Ekanger2024}. The next most important input variable is the limiting baryonic NS mass which yields a model flux range $\Phi=2.80-6.14~\mathrm{cm^{-2}~s^{-1}}$. For comparison, the choice of stellar distribution yields a range of $3.06-5.09~\mathrm{cm^{-2}~s^{-1}}$, making the third largest impact. Binary evolution changes both the number of stars that reach core collapse and the distribution of their core masses. The single star and fiducial binary choices span $3.06-3.78~\mathrm{cm^{-2}~s^{-1}}$. Among the binary populations varying the common envelope and rotation prescriptions gives $3.45-5.09~\mathrm{cm^{-2}~s^{-1}}$.
Other inputs have smaller impacts, e.g., the one-parameter and two-parameter collapse criteria give a smaller DSNB flux spread of $3.57-3.78~\mathrm{cm^{-2}~s^{-1}}$ with other inputs fixed to fiducial ones. These highlight the importance of the core-collapse rate and limiting proto-NS mass inputs. Further, we safely adopt the two-parameter criterion for the fiducial spectrum and for comparisons of models. 

\begin{table*}[t]
\centering
\begin{ruledtabular}
\begin{tabular}{l|cccc}
 & \multicolumn{2}{c}{
 Integrated flux $\Phi$ [$\mathrm{cm^{-2}~s^{-1}}$]}
 & \multicolumn{2}{c}{Spectral fit, 13.3-35~MeV} \\
Model or input varied
 & 10-35~MeV & 13.3-35~MeV & $\tau_{\rm eff}$ [MeV] & $A$ [$\mathrm{cm^{-2}~s^{-1}~MeV^{-1}}$] \\
\hline
Fiducial model
 & 7.84 & 3.78 & 4.46 & 17.10 \\
\hline
Single vs.\ fiducial binary synthesis
 & 6.33-7.84 & 3.06-3.78 & 4.46-4.53 & 13.64-17.10 \\
Binary population prescriptions
 & 7.09-10.21 & 3.45-5.09 & 4.45-4.68 & 14.89-19.95 \\
All stellar-population choices
 & 6.33-10.21 & 3.06-5.09 & 4.45-4.68 & 13.64-19.95 \\
Explosion engine
 & 6.42-8.58 & 2.83-4.18 & 3.97-4.53 & 16.71-20.69 \\
Collapse criterion
 & 7.52-7.84 & 3.57-3.78 & 4.38-4.46 & 17.10-17.38 \\
Limiting proto-NS mass
 & 6.11-11.68 & 2.80-6.14 & 4.18-5.09 & 16.53-17.40 \\
BH spectral pinching
 & 7.77-7.87 & 3.62-3.87 & 4.24-4.81 & 13.54-20.12 \\
Flavor conversion
 & 6.48-8.44 & 3.14-4.06 & 4.45-4.51 & 13.64-18.61 \\
Core-collapse rate normalization
 & 5.20-15.08 & 2.50-7.26 & 4.46 & 11.34-32.88 \\
\hline
All inputs varied
 & 2.88-47.85 & 1.32-25.37 & \multicolumn{2}{c}{--} \\
\end{tabular}
\end{ruledtabular}
\caption{Dependence of the $\bar\nu_e$ DSNB on the model inputs.
The first row gives the fiducial prediction. Each subsequent row
gives the range obtained by varying the indicated input while holding
the other inputs at their fiducial values. The last row varies all
inputs together. The parameters $\tau_{\rm eff}$ and
$A$ describe the DSNB spectrum via Eq.~(\ref{eq:dsnb_tail_fit}) and are fitted over
$13.3-35$~MeV. Note that $\tau_{\rm eff}$ is an effective temperature different from the source neutrino spectral temperature. 
Each column gives its own extrema.}
\label{tab:dsnbinputranges}
\end{table*}

Varying all inputs together results in an integrated DSNB flux
that spans $1.32-25.37~{\rm cm^{-2}~s^{-1}}$ across our full
model space (see Tab.~\ref{tab:dsnbinputranges}). This range includes extreme models that require multiple inputs to be moved to their extrema. The uncertainty in the cosmic star formation rate propagates to the normalization of the core-collapse rate through Eq.~\eqref{eqn:CCNSrate}. Since we vary this normalization at fixed redshift dependence according to Eq.~\eqref{eqn:CCNSeRescaling}, the predicted DSNB flux simply scales linearly with the core-collapse rate. Fixing the core-collapse rate to its nominal value, the prediction spans $2.11-11.07~\mathrm{cm^{-2}~s^{-1}}$ (green dashed in Fig.~\ref{fig:DSNBindication}). The low-flux model corresponds to the isolated star simulations with the N20 engine  and $M_{\rm NS,b}^{\rm lim}=2.3~M_\odot$. The high-flux model corresponds to a binary population with extrapolated post-merger rotation and $\alpha_{\rm CE}\lambda=0.1$, the W20 engine and $M_{\rm NS,b}^{\rm lim}=3.5~M_\odot$. Both use $\alpha_{\rm BH}=3$. 

The high-flux model (upper green dashed in Fig.~\ref{fig:DSNBindication}) predicts a flux approximately three times the SK indication. Even allowing the core-collapse rate to its $1 \sigma$ lower error, the prediction remains above the $1 \sigma$ interval of the SK-indication. Thus, this model is seen to be in tension with the SK signal indication, and implies present indication already constrains extreme theoretical combinations. On the other hand, while the low-flux model (lower green dashed in Fig.~\ref{fig:DSNBindication}) is below the SK best fit, adopting the $1 \sigma$ higher core-collapse rate yields a prediction that is within the $1 \sigma$ interval of the SK indication. Quantifying the statistical significance of these results requires a dedicated experimental analysis beyond the scope of the current paper.

The SK indication can thus be accommodated within our fiducial astrophysical assumptions. However, the integrated flux alone does not uniquely determine the underlying astrophysical inputs. As discussed next,  more informative are the combinations of inputs that are in tension with the SK indication and those that remain degenerate. For completeness, App.~\ref{appendixA} provides the corresponding spectra for IH and for the case without flavor conversion. Also, our fiducial DSNB spectrum lies within the rate band of \kresse{}, while our highest flux binary model extends above it (see Fig.~\ref{fig:dsnbFlux_theoryCompare} in the Appendix).

\subsection{Spectral Hardness and Black Hole Formation}
\label{subsec:otherwork}

DSNB models with similar integrated fluxes can differ in how their
spectra decrease with energy, i.e., the spectral hardness. We quantify the slope by fitting the predicted
$\bar\nu_e$ spectrum over $13.3-35$~MeV with the Fermi-Dirac occupation function,
\begin{equation}
  \frac{d\Phi_{\bar\nu_e}}{dE}=\frac{A}{e^{E/\tau_{\rm eff}}+1},
  \label{eq:dsnb_tail_fit}
\end{equation}
where $A$ is a free normalization and we use $\tau_{\rm eff}$ to distinguish from the source neutrino spectral temperature. That is, $\tau_{\rm eff}$ is the effective temperature of the DSNB spectrum at Earth after redshift effects, which is different from the temperature of the neutrino emission at source. For example, the 6~MeV temperature parameter of the Horiuchi et al.~\cite{Horiuchi_2009}~template used by SK (dotted red in Fig.~\ref{fig:DSNBindication}) describes the temperature at the source. These are different from $\tau_{\rm eff}$. The source temperature provides a suitable way to compare to core-collapse theories. We use $\tau_{\rm eff}$ as a convenient way to compare DSNB spectral hardness. For our fiducial model we find $\tau_{\rm eff}=4.46$~MeV. For other models, see the last two columns of Tab.~\ref{tab:dsnbinputranges}. 

\begin{figure}[t]
    \centering
    \includegraphics[width=1.0\linewidth]{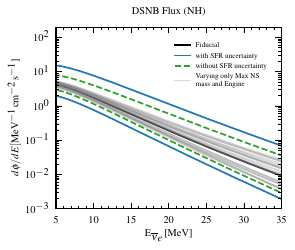}
    \caption{Effect of the limiting baryonic NS mass and central engine on the $\bar\nu_e$ DSNB flux. Gray curves vary both inputs with the others held at their fiducial values. The black curve and the green and blue envelopes are as in Fig.~\ref{fig:DSNBindication} (NH, two-parameter criterion).}
    \label{fig:DSNBFluxMaxNSandEngine}
\end{figure}

In Fig.~\ref{fig:DSNBFluxMaxNSandEngine} we show the spectra obtained
by varying the explosion engine and the limiting baryonic NS mass
with the other inputs fixed to fiducial choices. Increasing the limiting mass from
$2.3$ to $3.5~M_\odot$ raises $\tau_{\rm eff}$ by approximately
$0.41-1.1$~MeV between these endpoints across the five engines.
For the fiducial W18 engine, the corresponding change is from
4.18 to 5.09~MeV, representing the largest $\tau_{\text{eff}}$ in Tab.~\ref{tab:dsnbinputranges}. For a given engine 
changing this threshold preserves the assigned collapse outcomes. A larger
limiting mass allows accretion-powered emission to continue longer
before BH formation, increasing the contribution of failed collapses
to the high-energy DSNB.

The engine and the emission spectrum also affect the DSNB spectral hardness. At otherwise
fiducial inputs the engine gives a spread of around 0.56~MeV in $\tau_{\rm eff}$, which is 
comparable to the 0.57~MeV from BH spectral pinching. In contrast,
varying the pinching changes the $13.3-35$~MeV flux only from
$3.62$ to $3.87~\mathrm{cm^{-2}~s^{-1}}$. The stellar population
prescriptions give a smaller spread in hardness of 0.23~MeV. The
flavor prescriptions give fitted scales between 4.45 and 4.51~MeV, see Tab.~\ref{tab:dsnbinputranges}.

For comparison with other spectral parametrizations  we also fit the
fiducial spectrum over $10-35$~MeV. This is also relevant for the analysis of data when detection thresholds are lowered. In this range
Eq.~\eqref{eq:dsnb_tail_fit} gives $\tau_{\rm eff}=4.33$~MeV. The
exponential parametrization of Lunardini and
Yang~\cite{lunardini_2026twoparameter} gives $\mathcal{E}_0=4.53$~MeV
and a differential flux at 20~MeV of
$\phi_{20}=0.19~\mathrm{cm^{-2}~s^{-1}~MeV^{-1}}$. The two
energy scales describe the falloff of the same diffuse spectrum.
App.~\ref{appendixC} gives the fit parameters for the fiducial
and extreme flux models.

\section{\label{sec:Discussion}  Toward DSNB Astrophysics}

The Super-Kamiokande DSNB indication provides a first observational reference
for interpreting the DSNB in terms of its source population. For the
spectral template adopted by SK,  the inferred $\bar\nu_e$ flux is close
to our fiducial prediction, while our highest flux models are in tension
with the SK result at the central core-collapse rate
(see Sec.~\ref{subsec:dsnb_sk}). Several inputs contribute to such high
flux prediction including the explosion engine and the
limiting proto-NS mass. The comparison therefore tests their combined
effect. 

SK obtained its flux by fitting the normalization of an assumed
signal spectrum~\cite{Super-Kamiokande:2026sha}. However, measuring the slope of that
DSNB spectrum would provide a further important test of the underlying astrophysics.

The distinction is clearest for the cosmic core-collapse rate and BH
formation. Increasing the rate normalization raises the DSNB flux at every
energy by the same factor. In a failed explosion a larger limiting
proto-NS mass allows more accretion and neutrino emission before the BH forms. In our models this raises the integrated flux and
hardens the spectrum. Binary evolution also changes the flux through
both the number of collapses and the distribution of progenitor cores,
but produces a smaller change in $\tau_{\rm eff}$ across the populations
we considered. Thus, among models with comparable integrated fluxes 
a harder measured spectrum would favor a larger contribution of
high-energy neutrinos from BH forming collapses.

Continued observations at SK, together with measurements at experiments such as
JUNO~\cite{Mo:2026hzv} and Hyper-Kamiokande~\cite{Kisiel:2026ckx},
could test these predictions through the distribution of event energies with increased statistics.
A joint experimental analysis could fit a common $\bar\nu_e$ flux $\Phi$ and
spectral scale $\tau_{\rm eff}$ to the reconstructed energy distributions,
accounting for the interaction cross section and each detector's
efficiency, energy response and backgrounds. The effective temperature may be used 
to help distinguish an overall increase in flux from an enhanced
high energy contribution. Similarly, the relative numbers of events at lower 
and higher energies may be used. Further, important complementary role can be 
played by detection of other DSNB components, such as electron neutrinos at DUNE~\cite{DUNE:2020ypp} or all flavors with coherent scattering experiments~\cite{Strigari:2009bq}.

Independent constraints on the core-collapse history, for example arising from new direct supernova measurements and SFR measurements, will clearly sharpen the interpretation of a measured spectrum. Importantly the DSNB can probe the population of collapses that emit neutrinos even when they fail to produce a bright supernova.

\section{Conclusions}
\label{sec:Conclusion}

The SK indication of DSNB provides an observational reference   for models of
stellar core collapse. We presented
systematic interpretation of this indication by combining single  and
binary star population synthesis with simulated neutrino emission from
successful supernovae leading to NSs and failed explosions leading to BHs. We calibrated the two-parameter
criterion on the isolated star collapse
simulations that supply the neutrino spectra. Employing this methodology, we analyzed and compared 10,800 DSNB model predictions including combination variations of stellar populations,
binary evolution prescriptions, explosion engines, assumptions about
BH formation and neutrino emission, flavor conversion  and the cosmic
core-collapse rate.

Our fiducial model predicts an integrated $\bar\nu_e$ flux of
$3.78~\mathrm{cm^{-2}~s^{-1}}$ over $13.3-35$~MeV, in proximity to the SK
best-fit for the spectral template used in the data analysis. At the
nominal core-collapse rate, our highest flux models predict approximately
three times the SK best-fit flux and are in tension with data.
This tension applies to a combination of binary evolution, explosion
engine and limiting proto-NS mass. Several considerations of these inputs
result in similar fluxes, which thus implies limitations of what the integrated 
flux by itself can establish about any one of these quantities.

In the future, the slope of the DSNB will provide a useful complementary 
information for interpretation. Among the
inputs varied individually, the core-collapse rate normalization
produces the largest spread in integrated flux. Since we consider its
redshift dependence to be limited, changing this normalization simply rescales the
spectrum uniformly in energy. The limiting baryonic mass of the
proto-NS has the largest effect on the slope and also changes the flux. In a failed explosion 
a higher threshold allows accretion-powered neutrino emission to
continue longer before BH formation. Raising the threshold from
$2.3$ to $3.5~M_\odot$ increases the fitted spectral scale
$\tau_{\rm eff}$ by approximately $0.41-1.1$~MeV across the five engines
considered. Binary evolution and flavor conversion produce smaller
changes in $\tau_{\rm eff}$ within our model grid. To a lesser degree,
the explosion engine and the spectral pinching of emission from failed collapses 
also affect the slope. Thus, more data will be needed to determine the mass threshold.

Our analysis results motivate efforts for increased DSNB statistics and future observations. Joint experimental constraints on the integrated
flux and spectral hardness can enable disentangling degenerate quantities 
affecting the DSNB. Increased detection statistics, from experiments such as SK, 
and also beyond in JUNO, Hyper-Kamiokande, and DUNE, will enable probing 
distributions of DSNB  event energies that
could distinguish a larger overall collapse rate from an enhanced
high energy contribution from BH forming collapses. This is one of the central
prospects for DSNB astrophysics: the neutrino spectrum can probe the
collective emission of stellar collapses across cosmic history,
including those that form BHs without producing a bright
supernova.

\begin{acknowledgments}
We thank Nick Ekanger and Andrew Gustafson for useful discussions, as well as Prajwal Polavarapu, David Caruso, Andrea Caruso and Sarah Healy for assistance with software implementation.  We thank Daniel Kresse and Hans-Thomas Janka for providing supernovae neutrino emission simulation data.
A. Caruso  would like to thank V. Takhistov for hosting him for internship at QUP, KEK in Japan during the project. The work was supported by the World Premier International Research Center Initiative (WPI), MEXT, Japan. V.T. acknowledges support in part by the MEXT SPReAD Grant No. 26304205. S.H.~is supported in part by JSPS KAKENHI grant No.~23H04899.
\end{acknowledgments}

\appendix

\section{Binary Evolution Prescriptions}
\label{app:binary}

The binary populations used in Sec.~\ref{subsec:binarypop} are drawn
from the synthesis of \horiuchi{}, based on the binary evolution
methods of Refs.~\cite{Hurley_2002,Kinugawa_2014}. We summarize the
prescriptions that distinguish the population models and specify how
the resulting core-collapses are counted.

Mass transfer begins when the donor star fills its Roche lobe. Its
dynamical stability depends on how the donor radius and the
Roche lobe radius $R_L$ respond to mass loss. For conservative mass
transfer the synthesis approximates the Roche lobe response by
\begin{equation}
    \zeta_{\rm L} =
    \frac{d\ln R_{\rm L}}{d\ln M_1}
    \simeq 2.13 \frac{M_1}{M_2}-1.67 ,
    \label{eqn:rocheResponse}
\end{equation}
where $M_1$ and $M_2$ are the donor and companion masses.
The corresponding adiabatic response of the donor star 
$\zeta_* = d\ln R_{1,\rm ad}/d\ln M_1$  depends on its evolutionary
state~\cite{Tout_1997,Horiuchi_2021}. For $\zeta_*>\zeta_{\rm L}$ 
mass transfer is dynamically stable  and the companion accretes the
mass lost by the donor. For $\zeta_*<\zeta_{\rm L}$  the synthesis
treats the transfer as unstable and initiates common envelope
evolution.

For a giant donor with a companion that retains its envelope  the
separation after common envelope ejection  $a_f$  follows from
\begin{equation}
    \alpha_{\rm CE}\left(
        \frac{G M_{1,\rm c} M_2}{2a_f}
        -\frac{G M_1 M_2}{2a_i}
    \right)
    = \frac{G M_1 M_{1,\rm env}}{\lambda R_1} ,
    \label{eqn:bindEnergy}
\end{equation}
where $a_i$ is the initial separation, $R_1$ is the initial donor
radius, and $M_{1,\rm c}$ and $M_{1,\rm env}$ are its core and
envelope masses. Here $\alpha_{\rm CE}$ is the efficiency with which released
orbital energy unbinds the envelope, and $\lambda$ parametrizes the
envelope binding energy~\cite{Ivanova_2020}. If both stars are
giants  the energy balance includes both envelopes. At fixed stellar
properties a smaller $\alpha_{\rm CE}\lambda$ requires a greater decrease in
orbital separation to eject the envelope and thus favors mergers.
The synthesis identifies a merger when $a_f$ is smaller than the
sum of the remnant stellar radii. Additional prescriptions for donor stars are given in \horiuchi{}.

The synthesis models the effect of rapid rotation after a merger by
rescaling the CO core mass relative to that of a nonrotating star of
the same total mass. With $m=M_{\rm ZAMS}/M_\odot$ the dimensionless
factors fitted by \horiuchi{} are
\begin{equation}
\left\{
\begin{aligned}
    f_{\rm L}(m) &= 53.4~m^{-3/2}+0.847, \\
    f_{\rm T}(m) &= 0.123~m+0.392 .
\end{aligned}
\right.
\label{eqn:limongi}
\end{equation}
The high mass fit $f_{\rm L}$ is based on the rotating models of
Ref.~\cite{Limongi_2017}. The low mass fit $f_{\rm T}$ uses models
calculated with the stellar evolution code described in
Ref.~\cite{Takahashi_2014}.

\begin{figure}[t]
    \centering
    \includegraphics[width=1.0\linewidth]{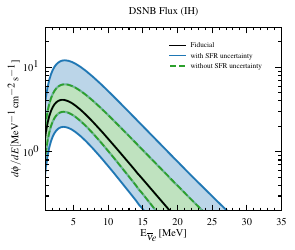}
    \caption{Predicted $\bar\nu_e$ DSNB spectra for MSW flavor conversion
with IH and the two-parameter collapse criterion.
The black curve uses the fiducial astrophysical inputs. The green
curves enclose the model predictions at the central core-collapse rate.
The blue curves also include the uncertainty in the rate normalization.}
    \label{fig:dsnbFlux_IH}
\end{figure}

The  fiducial  prescription uses $f_{\rm T}$ below
$13 M_\odot$ and $f_{\rm L}$ above that mass. The
 extrapolated  prescription uses $f_{\rm L}$ throughout 
extending the high mass fit below $13 M_\odot$. This choice is
particularly consequential for merger products near the threshold
for core-collapse. The  no-rotation  prescription sets the
factor to unity. In all three scenarios the CO core mass is limited to the
total stellar mass.

A nonmerging system can contribute one or two core-collapses 
depending on whether one or both components reach the collapse stage. A system
that merges before either component collapses contributes one event
if the merger product reaches collapse. We consider and sum over these channels
in the DSNB calculation, retaining the Type~II or Type~Ibc label of
each progenitor for the core structure assignment in
Sec.~\ref{sec:Methods}.

Following \horiuchi{}  we account for the change in the number of
collapses through the factor $f_b$ that is the ratio of the core-collapse
yield in a binary population to that in the corresponding isolated
population for the same initial stellar population. Thus a
non-merging binary system in which both stars collapse contributes two
events to the total. The treatment of progenitors outside the
neutrino emission grid is described separately in
Sec.~\ref{sec:Methods}.

\begin{figure}[t!]
    \centering
    \includegraphics[width=1.0\linewidth]{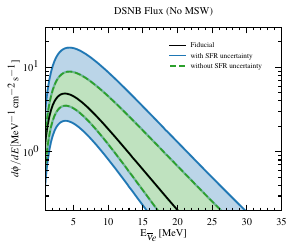}
    \caption{Predicted $\bar\nu_e$ DSNB spectra without flavor conversion,
using the two-parameter collapse criterion. The black curve uses the
fiducial astrophysical inputs. The green and blue envelopes show the
ranges at the central core-collapse rate and with the rate uncertainty
included, respectively.}
    \label{fig:dsnbFlux_noMSW}
\end{figure}

\section{Flavor Conversion}
\label{appendixA}

Our fiducial model assumed the MSW effect with NH to account for the dominant flavor conversions in the supernova prior to arrival at Earth. Here we display the DSNB fluxes with IH or without the MSW effect completely.

In Fig.~\ref{fig:dsnbFlux_IH} and~Fig.~\ref{fig:dsnbFlux_noMSW} we show how the
predicted electron antineutrino spectra change when the NH prescription of Fig.~\ref{fig:DSNBindication} is replaced by
IH or by propagation without flavor conversion.

\section{Comparisons and Fits to the DSNB Spectrum}
\label{appendixC}

\begin{figure}[t]
    \centering
    \includegraphics[width=1.0\linewidth]{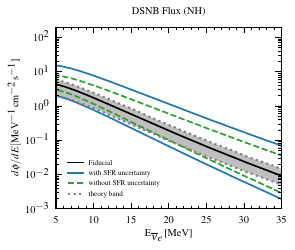}
  \caption{Comparison with the fiducial $\bar\nu_e$ spectrum of Kresse et al.~\cite{Kresse_2021} for NH. The gray
band bounded by squares gives their fiducial prediction with the adopted rate uncertainty. The black curve shows our fiducial spectrum for NH. The green and blue curves enclose our model predictions at the central rate and with the rate uncertainty included, respectively, for the two-parameter collapse criterion.}
    \label{fig:dsnbFlux_theoryCompare}
\end{figure}

Fig.~\ref{fig:dsnbFlux_theoryCompare} compares our NH
spectra with the fiducial prediction of \kresse{}
using the same range of core-collapse rate normalizations. Our fiducial
spectrum lies within the band considered in that work, while our highest flux binary models
extend  above it.

In the main text, we showed the effective temperature and normalizations for fiducial model and extrema models assuming NH. Here we display the same parameters, except with IH or without the MSW respectively.  Tab.~\ref{tab:dsnb_spectral_fits} gives the effective energy scale
$\tau_{\rm eff}$ and normalization $A$ obtained by fitting
Eq.~\eqref{eq:dsnb_tail_fit} in each of the two energy windows.
Tab.~\ref{tab:expfits} gives the exponential fits of the form used by Ref.~\cite{lunardini_2026twoparameter}. For the same
fiducial spectrum over $10-35$~MeV, the two fits give
$\tau_{\rm eff}\simeq4.33$~MeV and $\mathcal{E}_0\simeq4.53$~MeV, respectively.

\begin{table*}[t]
\centering
\begin{ruledtabular}
\begin{tabular}{ll|cccc}
 & & \multicolumn{2}{c}{Energy range 10--35~MeV}
   & \multicolumn{2}{c}{Energy range 13.3--35~MeV} \\
Flavor prescription & Flux scenario
 & $\tau_{\rm eff}$ [MeV] & $A$ [$\mathrm{cm^{-2}~s^{-1}~MeV^{-1}}$] & $\tau_{\rm eff}$ [MeV] & $A$ [$\mathrm{cm^{-2}~s^{-1}~MeV^{-1}}$] \\
\hline
NH & Fiducial     & 4.33 & 18.99 & 4.46 & 17.10 \\
   & Lowest flux  & 3.97 & 15.45 & 4.01 & 14.76 \\
   & Highest flux & 4.96 & 33.95 & 5.01 & 32.72 \\
\hline
IH & Fiducial     & 4.35 & 15.50 & 4.51 & 13.64 \\
   & Lowest flux  & 4.08 & 12.85 & 4.16 & 11.97 \\
   & Highest flux & 4.92 & 23.34 & 5.05 & 21.43 \\
\hline
No MSW & Fiducial     & 4.33 & 20.53 & 4.45 & 18.61 \\
       & Lowest flux  & 3.84 & 17.90 & 3.87 & 17.34 \\
       & Highest flux & 4.97 & 38.65 & 5.01 & 37.67 \\
\end{tabular}
\end{ruledtabular}
\caption{Fits to the predicted $\bar\nu_e$ DSNB using
Eq.~(\ref{eq:dsnb_tail_fit}) in two energy windows. All models use
the two-parameter collapse criterion and the central core-collapse
rate. For each flavor prescription, the three rows give the fiducial,
lowest flux, and highest flux scenarios. }
\label{tab:dsnb_spectral_fits}
\end{table*}

\begin{table}[t]
\centering
\begin{ruledtabular}
\begin{tabular}{l|ccc}
Flux scenario & $\phi_{20}$ & $\mathcal{E}_0$ & $\Phi$ \\
\hline
Fiducial                   & 0.19  & 4.53 & 1.56 \\
\hline
Highest flux, central rate & 0.60  & 5.25 & 5.02 \\
Lowest flux, central rate  & 0.10  & 4.12 & 0.79 \\
\hline
Highest flux, rate varied  & 1.15  & 5.25 & 9.65 \\
Lowest flux, rate varied   & 0.067 & 4.12 & 0.52 \\
\end{tabular}
\end{ruledtabular}
    \caption{Exponential fits over $10-35$~MeV for NH and
the two-parameter collapse criterion.
The differential flux at 20~MeV  $\phi_{20}$  is in
$\mathrm{cm^{-2}~s^{-1}~MeV^{-1}}$, and the exponential scale
$\mathcal{E}_0$ is in MeV. The last column gives the integrated flux
over $17.3-35$~MeV in $\mathrm{cm^{-2}\,s^{-1}}$.}
    \label{tab:expfits}
\end{table}

 \bibliographystyle{bibstyle.bst}
\bibliography{apssamp} 
\end{document}